\documentclass[a4paper,11pt]{article}
\usepackage{pos}

\title{Unleashing NA62's full physics potential: status and prospects}

\manuallySeparateAuthors
\author*[a]{Karim Massri}
\author[\dag]{ for the NA62 Collaboration}

\affiliation[a]{Physics Department, Lancaster University,\\
  Bailrigg, Lancaster LA1 4YW, United Kingdom}

\emailAdd{karim.massri@cern.ch}

\abstract{
The NA62 experiment at CERN collected a large sample of in-flight $K^+$ decays during Run 1 (2016--2018) and resumed data taking for Run 2 in 2021, with operations expected to continue through 2026.
This paper summarises the current status of several NA62 analyses and discusses
their prospects using the full Run 1+2 data set.}

\FullConference{13th International Conference on Kaon Physics (KAON2025)\\
8-12, September, 2025\\
Mainz, Germany\\}

\notes{\note{A.~Akmete, R.~Aliberti, F.~Ambrosino, R.~Ammendola, B.~Angelucci, A.~Antonelli, G.~Anzivino, R.~Arcidiacono, M.~U.~Ashraf,
T.~Bache
% ...
 }}

\begin{document}
\maketitle

\section{NA62 beam and detector}
The NA62 detector is described in detail in Ref.~\cite{bib:na62det}.
The 400~GeV/$c$ primary SPS proton beam impinges on a beryllium target producing a secondary hadron beam which, after being focussed and collimated by the beam optics, has a 6\% kaon component and a momentum of (75.0$\pm$0.8)~GeV/$c$.
A differential Cherenkov detector (KTAG) filled with $N_2$ and placed on the beam line provides identification and precise timing of the incoming kaons.
It is followed by a beam spectrometer (GTK), made of three silicon pixel stations of $6\times3$~cm$^2$ surface, exposed to the full 750~MHz beam rate, which measures the time, the position, and the 3-momentum of the beam particles before entering the evacuated fiducial decay region.
Downstream of the fiducial decay region, a magnetic spectrometer (STRAW), which consists of two pairs of straw chambers on either side of a dipole magnet, measures the momentum of the charged $K^+$ decay products.
A 17~m long RICH counter filled with neon gas is used to separate $\pi^+$, $\mu^+$~and~$e^+$.
The time of the charged decay products is measured both with the RICH and with an array of scintillators (CHOD) located further downstream.
Two hadronic calorimeters (MUV1 and MUV2) and a fast scintillator array (MUV3) provide further $\pi/\mu$ separation.
A set of photons vetoes (LAVs, LKr, IRC, SAC) hermetically cover angles up to 50~mrad to reject extra electromagnetic activity.

\section{NA62 data samples}
\begin{figure}[h]
  \centering
  \includegraphics[width=0.6\textwidth]{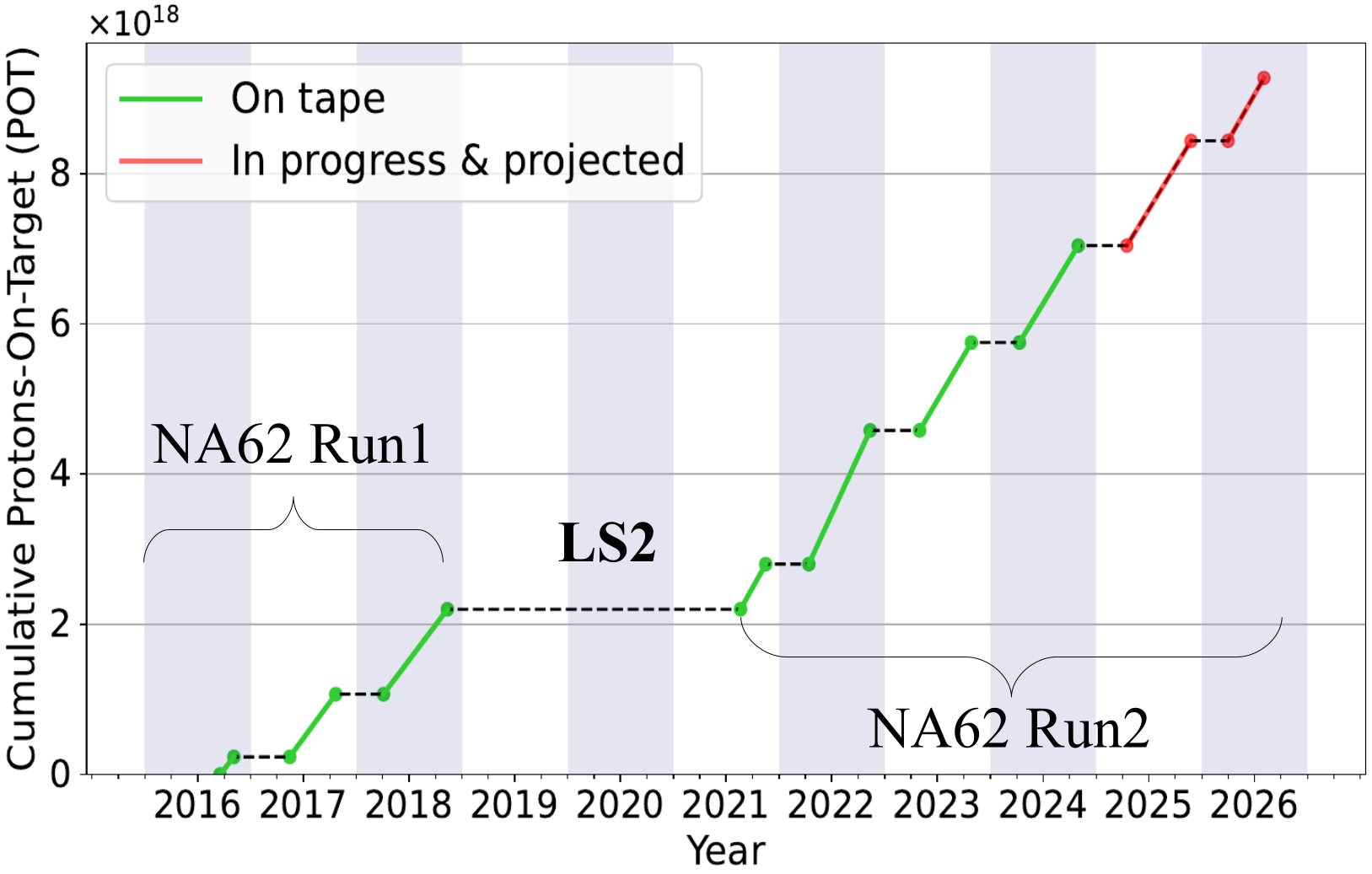}
  \caption{Cumulative protons on target (POTs) of the full NA62 data sample. The 2025-2026 projection assumes the same POTs/day as in 2024.}
  \label{fig:POTs}
\end{figure}

The NA62 experiment, which started collecting data in 2016, is expected to continue its data taking until the end of 2026. Figure~\ref{fig:POTs} shows the cumulative protons on target (POTs) of the full NA62 data sample. The 2025-2026 projection assumes the same POTs/day as in 2024.
The NA62 data samples collected before the Long Shutdown 2 (LS2) are referred to as ``NA62 Run 1'', while the ones collected afterwards are referred to as ``NA62 Run 2''. The NA62 Run 2 data samples have a typically higher beam intensity and benefit of several upgrades in the trigger and in the detector.

In addition to the standard NA62 data samples, other dedicated samples were collected, in order to extend the NA62 physics programme: a dataset collected in beam-dump mode and a minimum-bias low-intensity data sample.
The NA62 beam-dump data sample corresponds to $10^{18}$ POTs and was collected by dumping the primary SPS proton beam to a moveable collimator (TAX), and using the NA62 detector to detect neutral particles possibly produced in the collisions and decaying in the fiducial volume.
The minimum-bias low-intensity data sample was collected in two weeks of data taking (one in 2024, one in 2025) and is expected to have enough statistics to reach a $\mathcal{O}(0.1\%)$ statistical precision over all the main kaon decay modes.

\section{Prospects for the $K^+\rightarrow\pi^+\nu\overline{\nu}$ results}
The $K^+\rightarrow\pi^+\nu\overline{\nu}$ decay is a flavour changing neutral current process, highly suppressed due to quadratic GIM mechanism and to CKM suppression. The dominant contribution comes from the short-distance~(SD) physics of the top quark loop, with a small charm quark contribution and negligible long-distance~(LD) corrections. This makes the $K^+\rightarrow\pi^+\nu\overline{\nu}$ decay very clean theoretically and sensitive to physics beyond the Standard Model (SM), probing the highest mass scales among the rare meson decays~\cite{bib:crandals,bib:zprime,bib:mssm,bib:mssm2,bib:lhtparity,bib:lfuv}.

\begin{figure}[h]
  \centering
  \includegraphics[width=0.45\textwidth, height=0.385\textwidth]{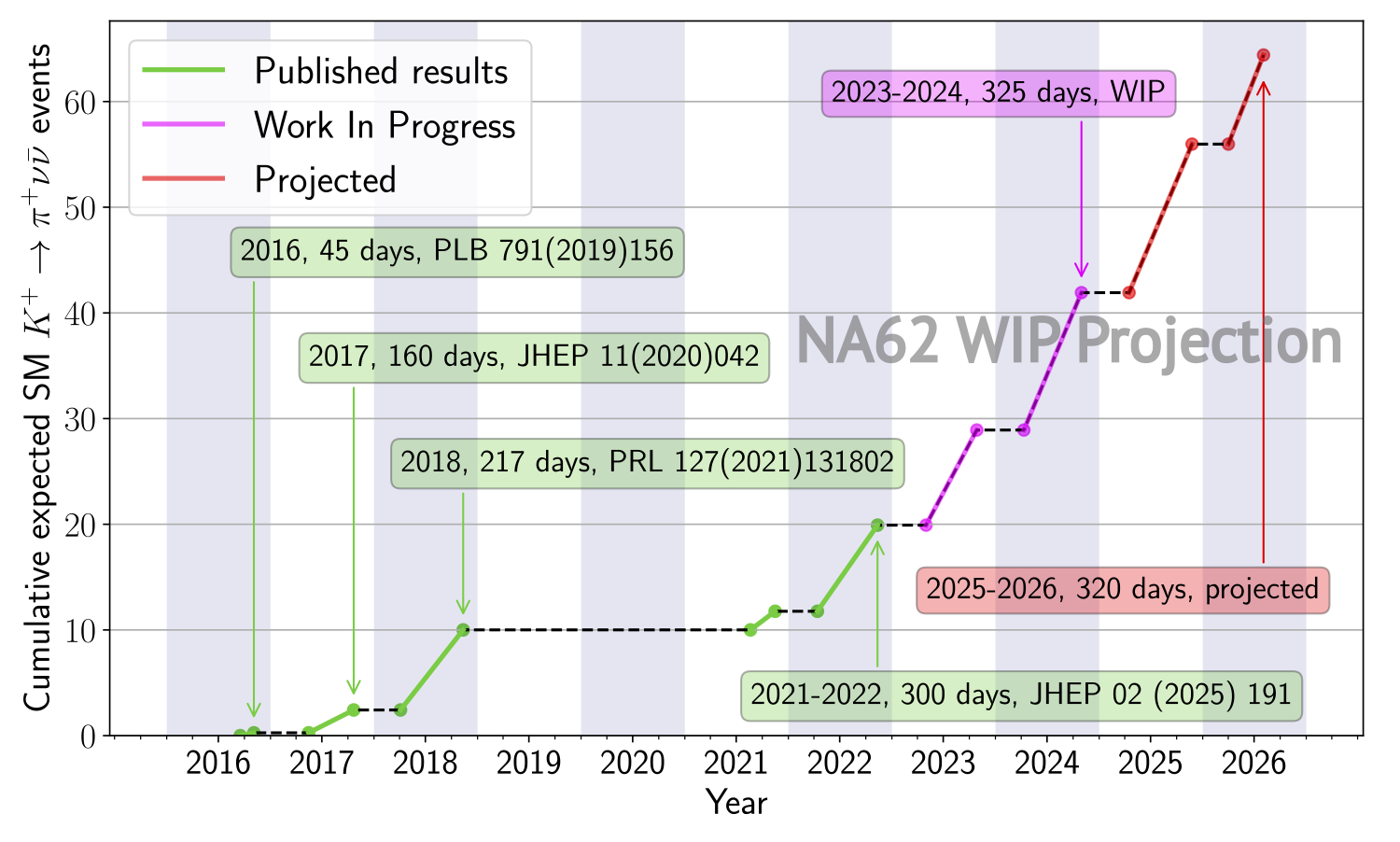}
  \includegraphics[width=0.45\textwidth]{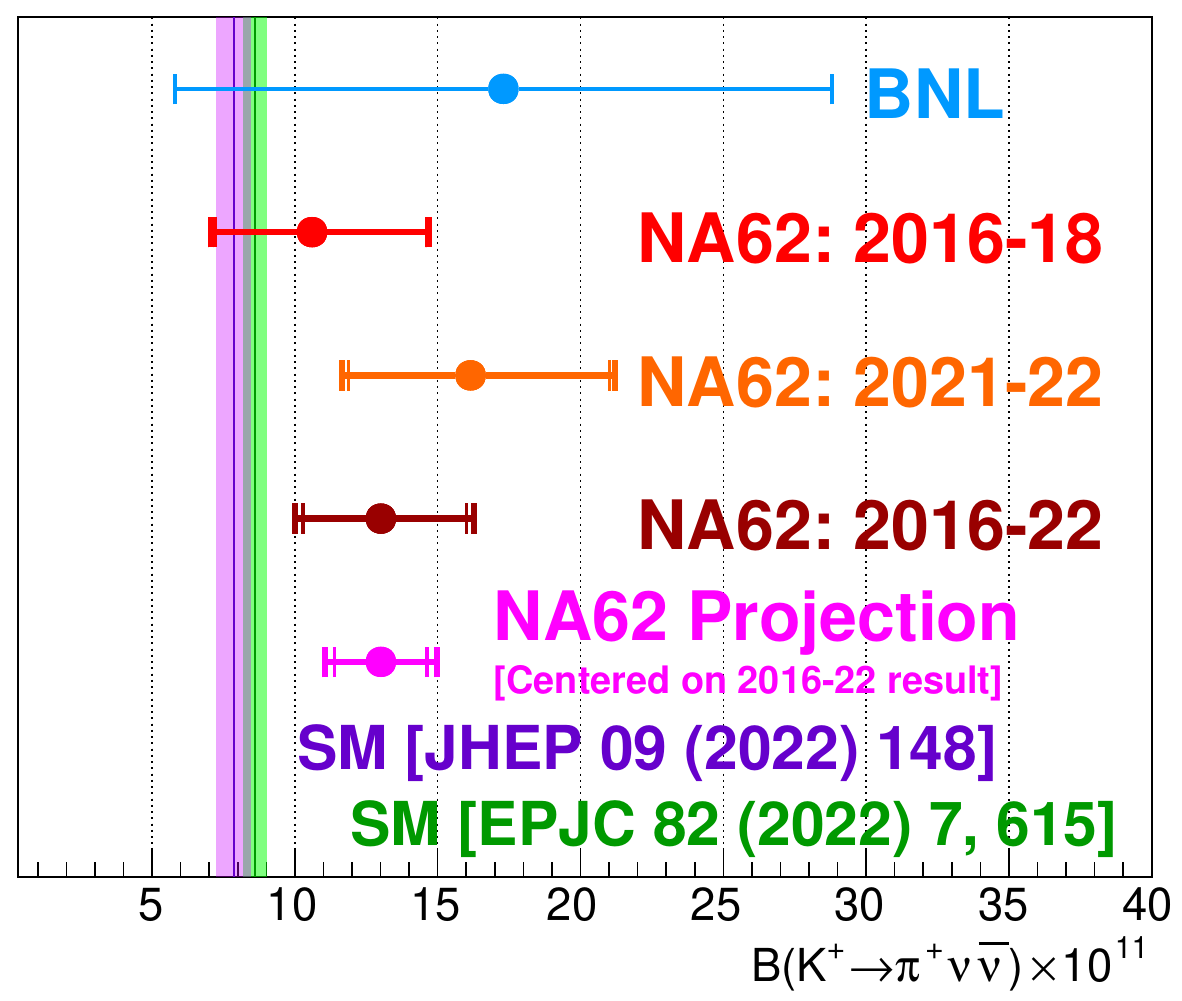}
  \caption{Left: Projection of the cumulative number of SM $K^+\rightarrow\pi^+\nu\overline{\nu}$ events. For the 2025-2026 sample, the same number of $K^+\rightarrow\pi^+\nu\overline{\nu}$ events/day as in 2024 has been assumed. Right: Projection of the $\mathcal{B}(K^+\rightarrow\pi^+\nu\overline{\nu})$ result using the full NA62 data sample. The same $B/S$ as in 2021-2022 has been assumed.}
  \label{fig:PNN}
\end{figure}

The latest NA62 result on the $K^+\rightarrow\pi^+\nu\overline{\nu}$ decay~\cite{bib:na62pnn2024}, which reached for the first time the 5$\sigma$ observation threshold, was obtained by analysing data collected from 2016 to 2022. Figure~\ref{fig:PNN} left shows the full NA62 data sample, in term of number of SM $K^+\rightarrow\pi^+\nu\overline{\nu}$ events.
For the 2016-2024 data samples, the actual number coming directly from the processed data is used, while, for the 2025-2026 sample, the same number of $K^+\rightarrow\pi^+\nu\overline{\nu}$ events/day as in 2024 has been assumed. As it can be seen from this figure, about a factor 3 more statistics than the one used for the 2016-2022 result is expected to be analysed when using the full NA62 dataset.
Considering such a statistical increase, and assuming the same background-over-signal ($B/S$) ratio as in 2021-2022, a precision at the level of 15--20\% is expected for the $\mathcal{B}(K^+\rightarrow\pi^+\nu\overline{\nu})$ measurement over the full NA62 dataset. The projected $\mathcal{B}(K^+\rightarrow\pi^+\nu\overline{\nu})$ result obtained using the full NA62 data sample is shown in Figure~\ref{fig:PNN} right, where it is compared with the other $K^+\rightarrow\pi^+\nu\overline{\nu}$ measurements and the SM predictions~\cite{bib:pnnburas,bib:pnndambrosio}.

\section{Prospects for the $K^+\rightarrow\pi^+\ell^+\ell^-$ results}
The $K^+\rightarrow\pi^+\ell^+\ell^-$ decays, as the $K^+\rightarrow\pi^+\nu\overline{\nu}$, are flavour-changing neutral current processes, highly suppressed due to quadratic GIM mechanism and to CKM suppression. Unlike the $K^+\rightarrow\pi^+\nu\overline{\nu}$, however, they are polluted by LD contributions, which makes their theoretical predictions much more challenging.

The latest NA62 result on the $K^+\rightarrow\pi^+\mu^+\mu^-$ decay~\cite{bib:na62pimumu}, which was based on 27k $K^+\rightarrow\pi^+\mu^+\mu^-$ decays with negligible background, was obtained by analysing data collected from 2016 to 2018 (NA62 Run 1). Considering the statistical increase of the full sample, a final sample of more than 100k $K^+\rightarrow\pi^+\mu^+\mu^-$ decays is expected in the full NA62 dataset.

No dedicated $K^+\rightarrow\pi^+e^+e^-$ results from NA62 are available to date. However, $K^+\rightarrow\pi^+e^+e^-$ candidates have been used as normalisation for several Lepton Flavour violating (LFV) and Lepton Number violating (LNV) searches~\cite{bib:na62pipi0eeLNV,bib:na62munueeLNV} based on NA62 Run 1 data. From these analyses, it is known that about 10k $K^+\rightarrow\pi^+e^+e^-$ candidates are present in NA62 Run1 dataset. Considering the statistical increase of the full sample, including the effect of the di-electron trigger upgrade during LS2, a final sample of more than 100k $K^+\rightarrow\pi^+e^+e^-$ decays is expected in the full NA62 dataset.

\begin{figure}[h]
  \centering
  \includegraphics[width=0.45\textwidth]{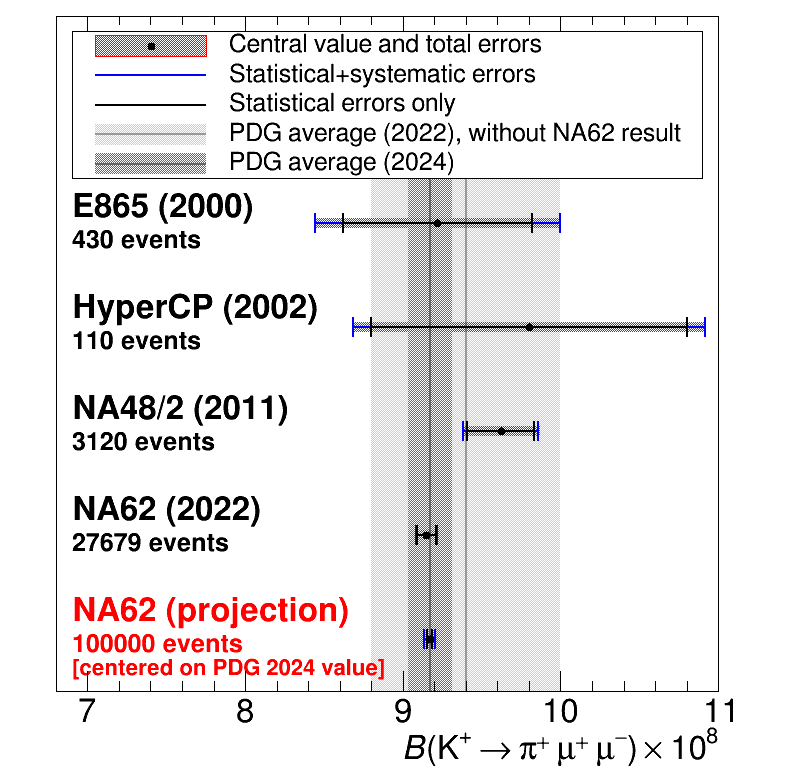}
  \includegraphics[width=0.45\textwidth]{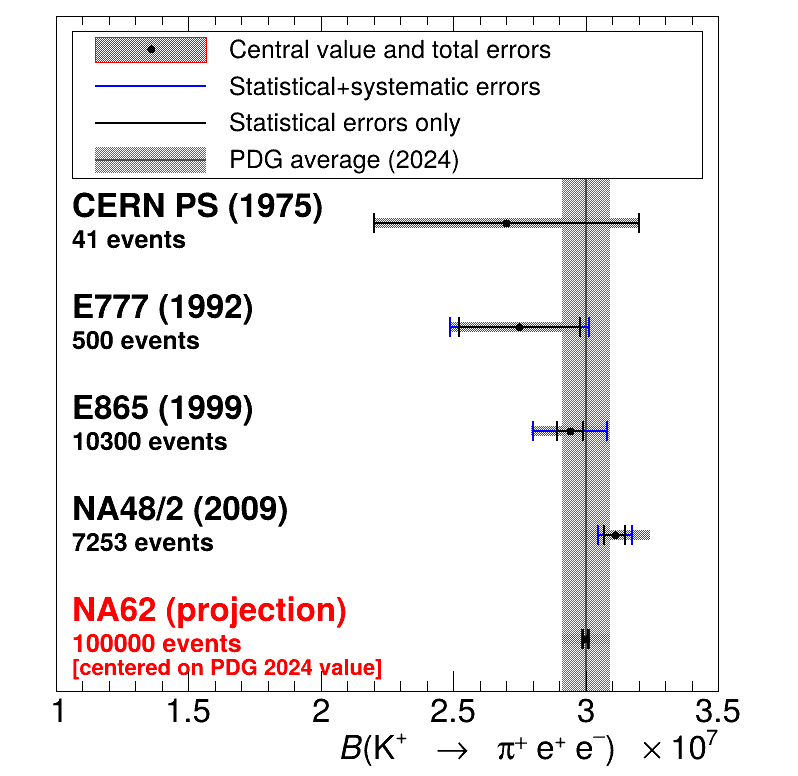}
  \caption{Projections of the $\mathcal{B}(K^+\rightarrow\pi^+\mu^+\mu^-)$ (left) and $\mathcal{B}(K^+\rightarrow\pi^+e^+e^-)$ (right) results using the full NA62 data sample.}
  \label{fig:Pill_BR}
\end{figure}

Figure~\ref{fig:Pill_BR} shows the projections for the $\mathcal{B}(K^+\rightarrow\pi^+\mu^+\mu^-)$ (left) and $\mathcal{B}(K^+\rightarrow\pi^+e^+e^-)$ (right) results using the full NA62 data sample.
For both channels, 100k signal events with negligible background and same systematic uncertainty (0.3\%) as the NA62 Run1 $K^+\rightarrow\pi^+\mu^+\mu^-$ result~\cite{bib:na62pimumu} have been assumed. In the $K^+\rightarrow\pi^+e^+e^-$ case, the same external error as in NA48/2~\cite{bib:na48/2piee}, which comes from the $\pi^0\rightarrow e^+e^-\gamma$ branching ratio, is assumed. However, as this external error has now become the limiting factor of the measurement, several mitigation strategies might be possible: 1) use a different normalisation (e.g. $K^+\rightarrow\pi^+\pi^+\pi^-$); 2) improve the $\mathcal{B}(\pi^0\rightarrow e^+e^-\gamma)$ measurement using the NA62 low-intensity data sample.

\begin{figure}[h]
  \centering
  \includegraphics[width=0.45\textwidth]{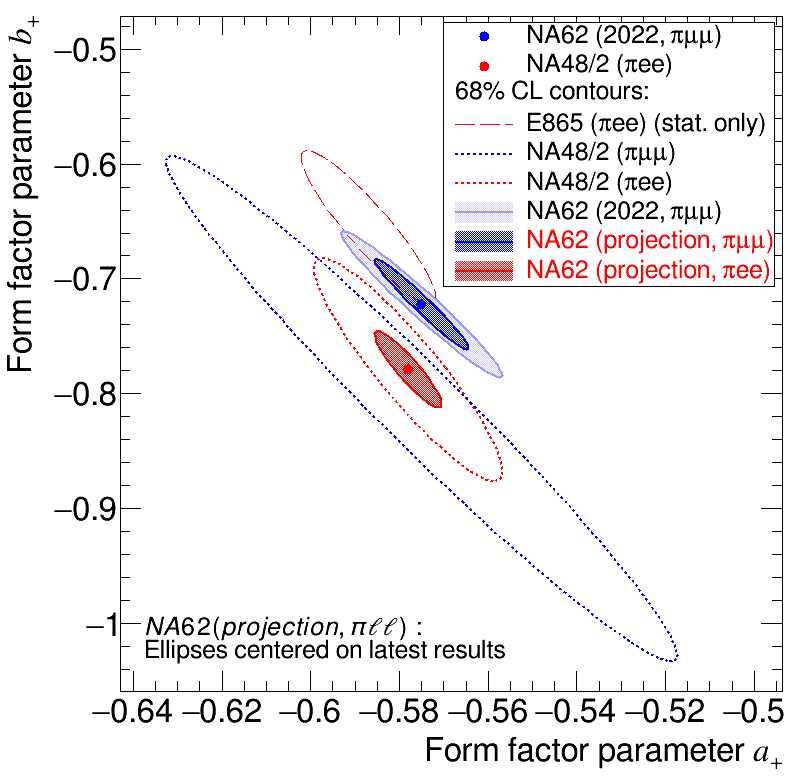}
  \includegraphics[width=0.45\textwidth, height=0.43\textwidth]{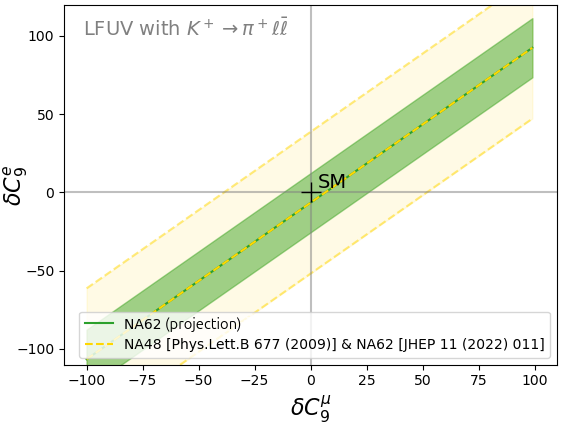}
 \caption{Left: projections for the $K^+\rightarrow\pi^+\ell^+\ell^-)$ form factor parameters. Right: Updated constrains on Lepton Universality Violation using the obtained form factor projections (plot from Ref.~\cite{bib:pnndambrosio} updated, courtesy of F. Mahmoudi).}
  \label{fig:Pill_FF}
\end{figure}

Despite the LD-dominated nature of the $K^+\rightarrow\pi^+\ell^+\ell^-$ decays, a stringent test of lepton universality violation can be carried out by considering the difference
$a_+^{\mu\mu} - a_+^{ee}$ between the form factors extracted from the muon and the electron channels. In this difference, the LD contributions ---being lepton universal---cancel, thereby isolating potentially SD-dominated effects that violate lepton universality~\cite{bib:crivellin2016}. Figure~\ref{fig:Pill_FF} left shows the updated projections for the $K^+\rightarrow\pi^+\ell^+\ell^-$ form factor parameters. The same assumptions as for the branching ratios are used. Figure~\ref{fig:Pill_FF} right shows the updated constrains on Lepton Universality Violation using the obtained form factor projections (plot from Ref.~\cite{bib:pnndambrosio} updated, courtesy of F. Mahmoudi).

\section{Prospects for $R_K=\mathcal{B}(K^+\rightarrow e^+\nu)/\mathcal{B}(K^+\rightarrow\mu^+\nu)$}
\begin{figure}[h]
  \centering
  \includegraphics[width=0.45\textwidth]{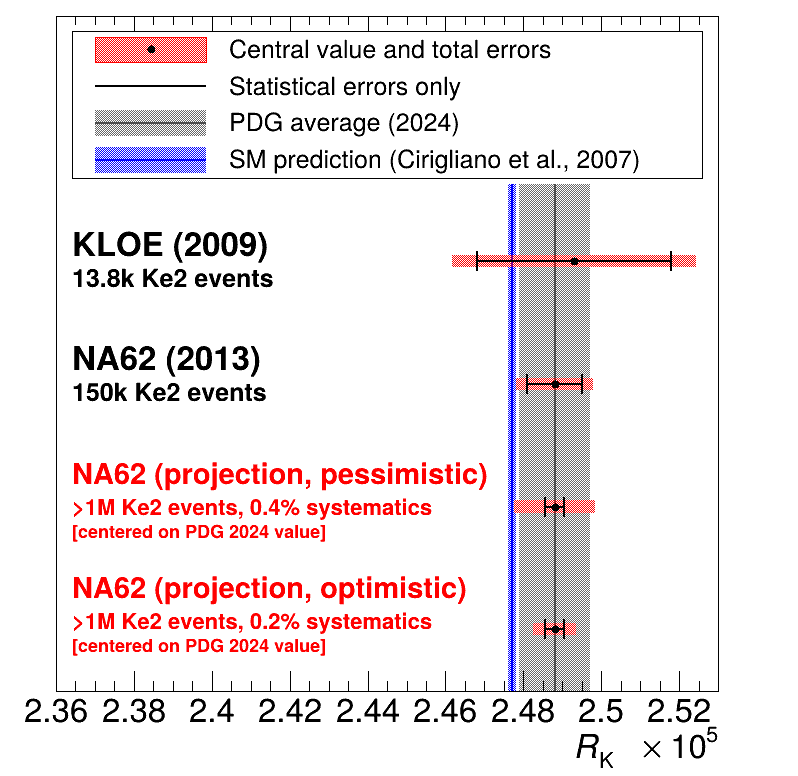}
  \includegraphics[width=0.45\textwidth]{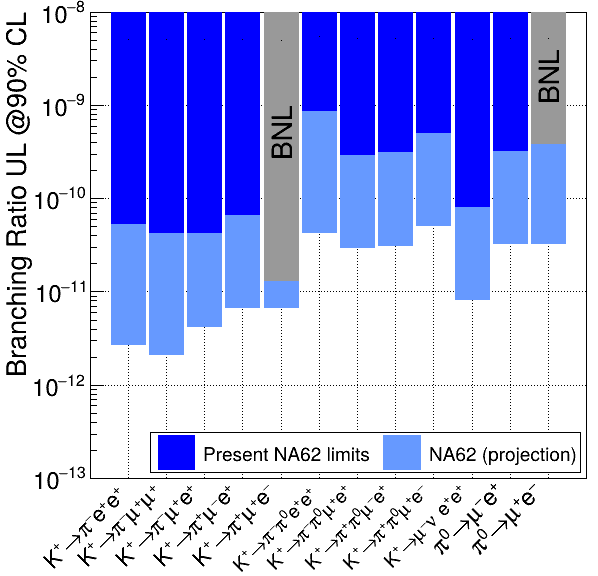}
  \caption{Left: Projection of the $R_K=\mathcal{B}(K^+\rightarrow e^+\nu)/\mathcal{B}(K^+\rightarrow\mu^+\nu)$ result using the full NA62 data sample. Right: Expected Upper Limits (90\% C.L.) for several LNF/LNV branching ratios, using the full NA62 data sample. }
  \label{fig:RKLNV}
\end{figure}

The currently most precise (0.4\%) experimental result on the $R_K=\mathcal{B}(K^+\rightarrow e^+\nu)/\mathcal{B}(K^+\rightarrow\mu^+\nu)$ was achieved by the NA62 collaboration, collecting simultaneously $K^+ \rightarrow e^+ \nu$ and $K^+ \rightarrow \mu^+ \nu$ decays with two separate trigger streams, in
a dedicated 2-year run (2007–2008) with the NA48/2 detector~\cite{bib:na62rk2013}.
The NA62 experiment offers a unique opportunity to further improve the $R_K$ measurement.
The NA62 Run 1 (2016–2018) dataset alone, containing more than $10^6$ reconstructed $K^+ \rightarrow e^+ \nu$ decays, leads to a
sub-permille statistical uncertainty on the $R_K$ observable.
In addition, thanks to its hermetic photon veto system and an unprecedented particle-identification capability, the NA62 detector allows a substantial reduction of the main systematic uncertainties of the mentioned $R_K$ measurement, mostly due to background contamination in the $K^+ \rightarrow e^+ \nu$ sample.
To fully exploit the potential of the NA62 dataset, a novel technique is used, which consists in measuring the $K^+\rightarrow\mu^+\nu$ decay rate by selecting $K^+\rightarrow\mu^+\nu$ decays with a subsequent $\mu \to e^+ \nu \overline{\nu}$ decay, as their
experimental signature is similar to the one of $K^+\rightarrow e^+\nu$ decays and are both collected by the same trigger stream. With this novel technique, the systematic uncertainties on the trigger and particle identification efficiencies due to the presence of different leptons in the final state cancel by construction.
The $R_K$ analysis is currently ongoing and is well advanced.
Fig.~\ref{fig:RKLNV} left shows the projection for the precision of the final $R_K$ measurement with the NA62 full data sample, considering two different scenarios for the systematic uncertainties.

\section{Prospects for LFV/LNV $K^+$ and $\pi^0$ decays}
Using the NA62 Run 1 dataset, NA62 established world-leading limits on ten LNF/LNV $K^+$ and $\pi^0$ decay modes~\cite{bib:na62pipi0eeLNV,bib:na62munueeLNV,bib:lnv1,bib:lnv2,bib:lnv3}. In all cases, the achieved sensitivity was not background-limited. Projections for these modes---as well as for two additional channels not studied with the Run 1 data---using the full NA62 data set are shown on the right-hand side of Fig.~\ref{fig:RKLNV}.
The projected limits 
reach the $10^{-11}$--$10^{-12}$ level, depending on the specific LNF/LNV mode.
While the higher statistics of the full NA62 data set enhance all channels uniformly, the di-electron modes additionally benefit from the trigger upgrades implemented during LS2, which further increase their yield by approximately a factor of two.

\section{Prospects for Dark Sector searches}
\begin{figure}[h]
  \centering
  \includegraphics[width=0.45\textwidth, height=0.35\textwidth]{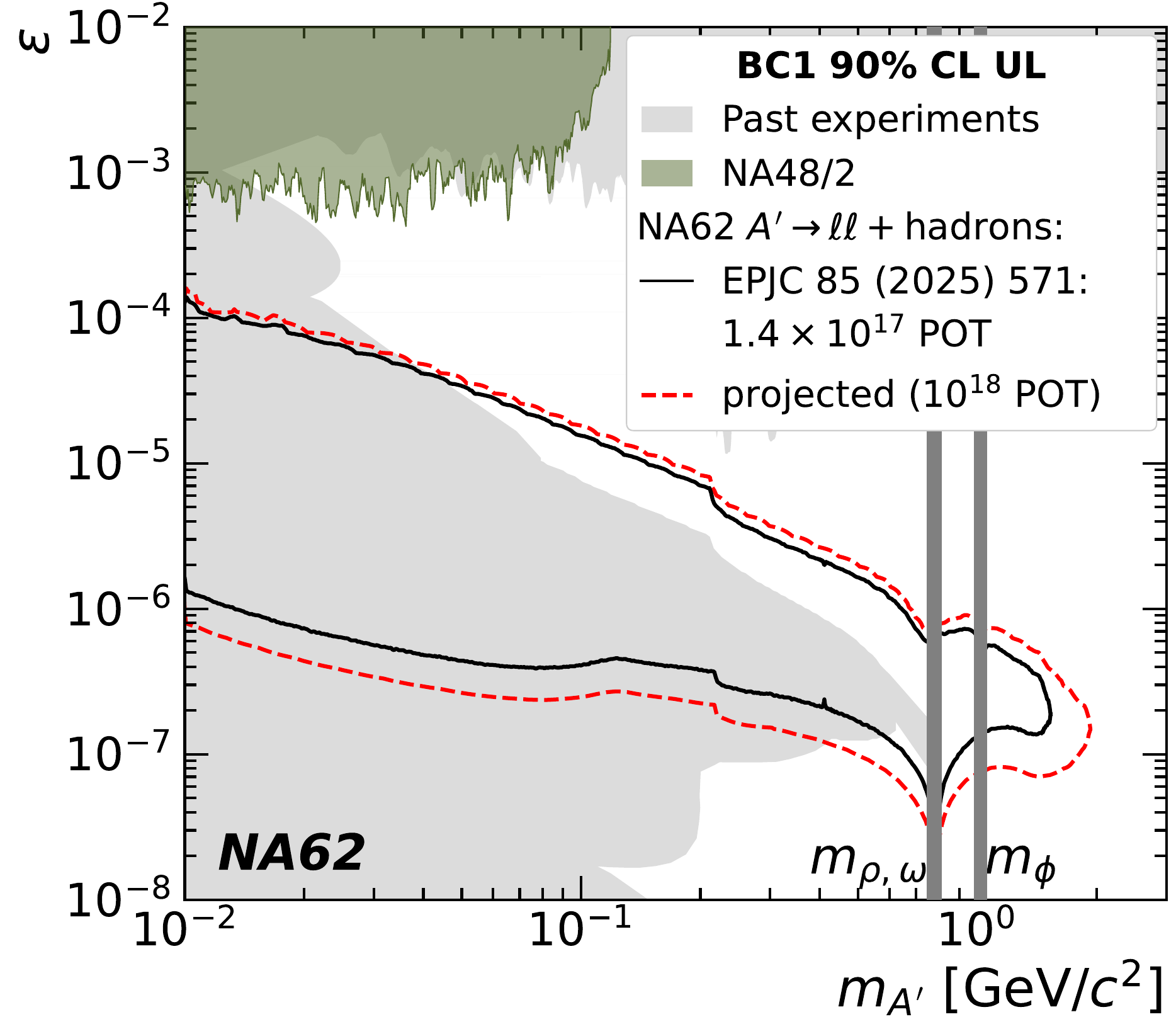}
  \includegraphics[width=0.45\textwidth]{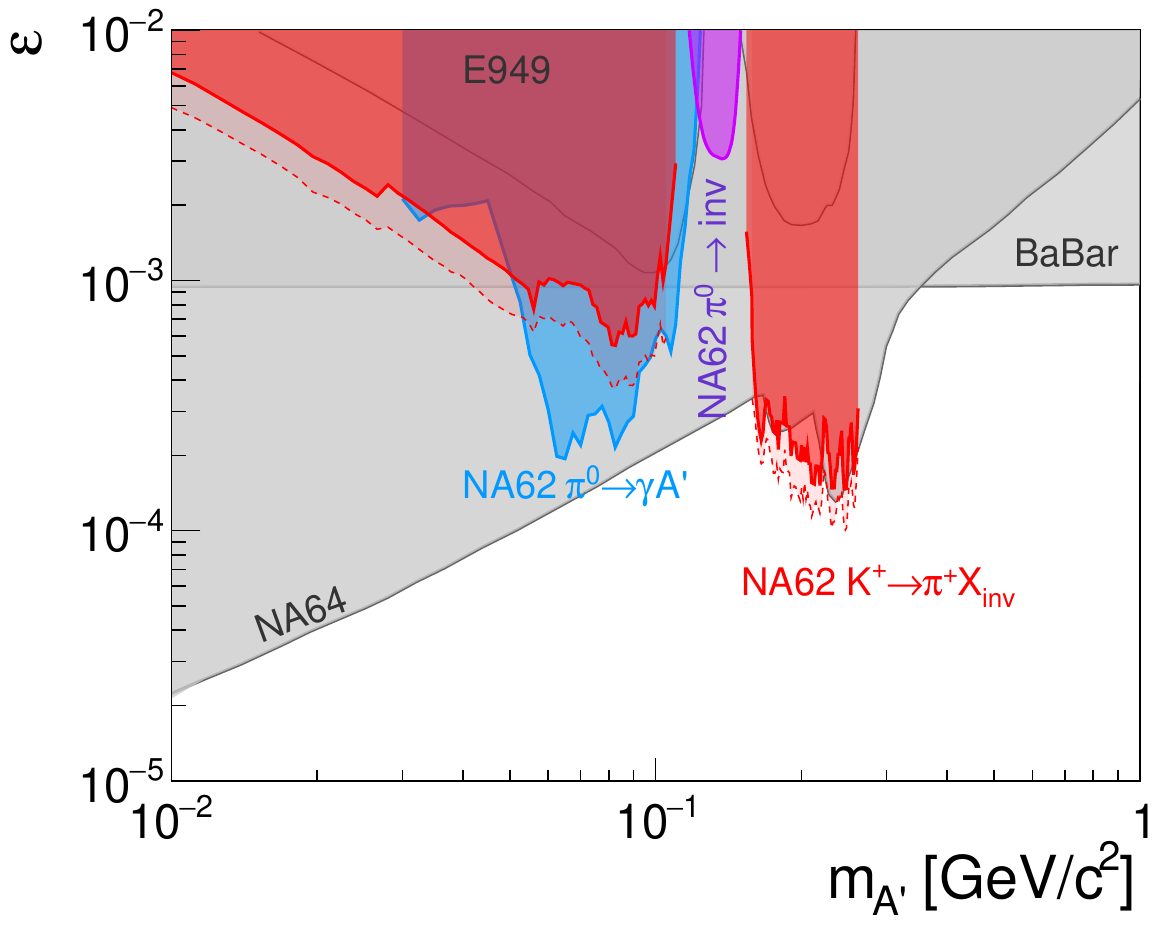}
  \caption{Exclusion regions at 90\% CL in the plane (mass, coupling), using the full NA62 data sample. Left: minimal Dark photon model (BC1); Right: Dark photon decaying invisibly (BC2).}
  \label{fig:DP}
\end{figure}

\begin{figure}[h]
  \centering
  \includegraphics[width=0.45\textwidth]{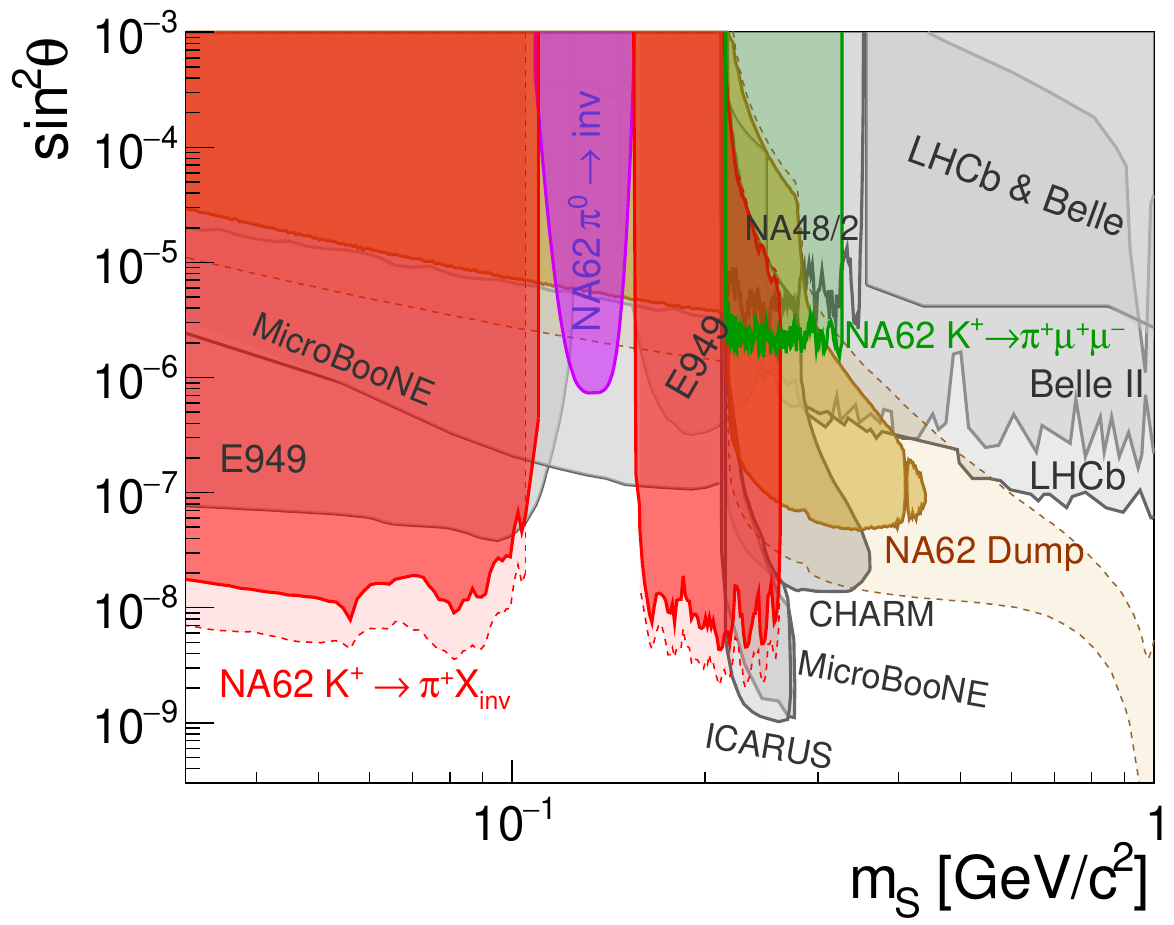}
  \includegraphics[width=0.45\textwidth,height=0.35\textwidth]{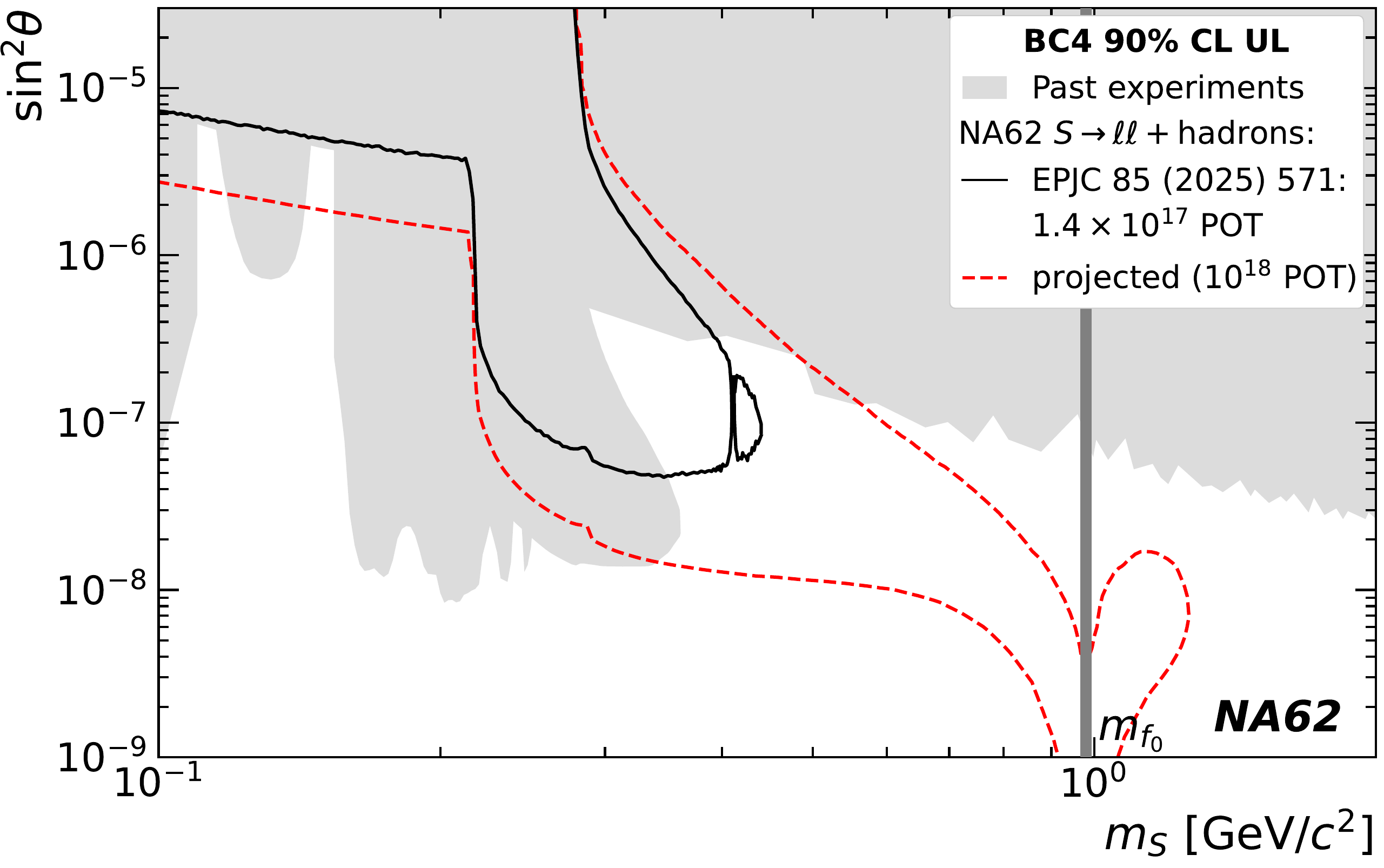}
  \caption{Exclusion regions at 90\% CL in the plane (mass, coupling) for the minimal dark scalar model (BC4), using the full NA62 data sample. Left: Overall NA62 reach below 1 GeV; Right: Full contour from the NA62-dump dataset.}
  \label{fig:DS}
\end{figure}

\begin{figure}[h]
  \centering
  \includegraphics[width=0.45\textwidth]{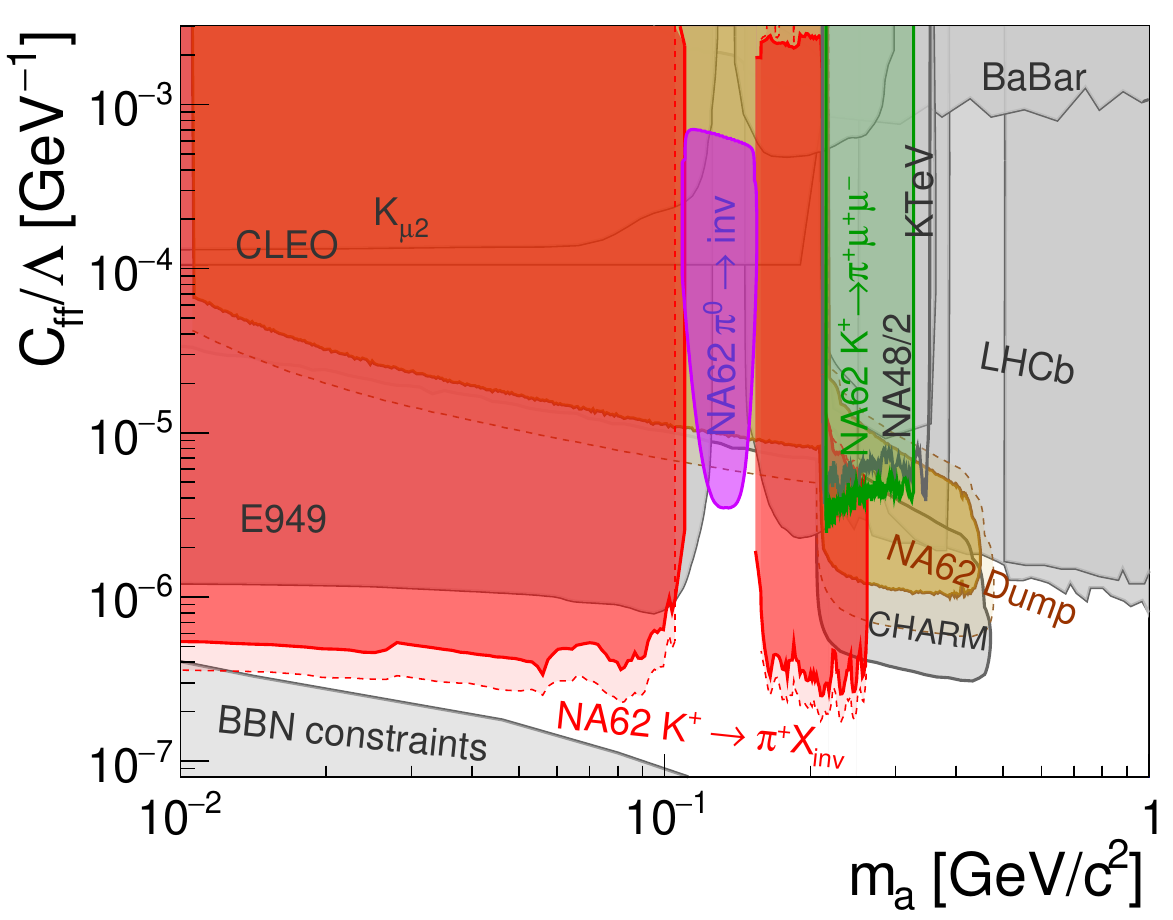}
  \includegraphics[width=0.45\textwidth]{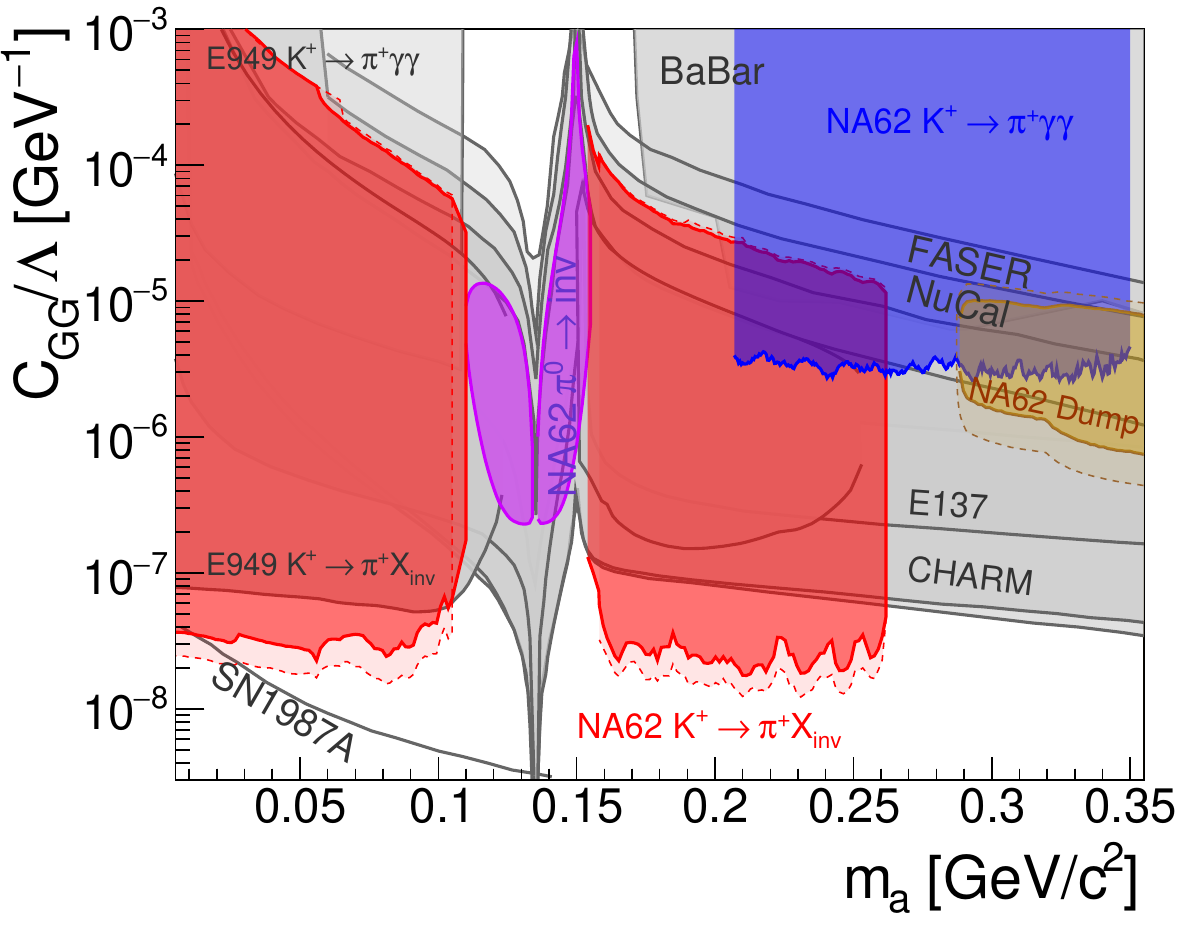}
  \caption{Exclusion regions at 90\% CL in the plane (mass, coupling), using the full NA62 data sample. Left: ALPs coupling to fermions (BC10); Right: ALPs coulpling to gluons (BC11).}
  \label{fig:ALP}
\end{figure}

NA62 has recently released updated results on multiple dark-sector searches, both through the
$K^+\to\pi^+X$ decay chain (with $X\to$ invisible, $X\to\ell^+\ell^-$, $X\to \gamma\gamma$)~\cite{bib:na62kpix} and through the analysis of a dedicated beam-dump dataset~\cite{bib:na62dump2025}.
Several exclusion regions at 90\% CL in the plane (mass, coupling) have been estimated using the full NA62 data sample, for different dark sector scenarios.
The results for the dark photon, dark scalar and ALP searches are summarised in Figures~\ref{fig:DP},~\ref{fig:DS}, and~\ref{fig:ALP}, respectively.
In addition to the provided contours, it is worth noticing that other stringent limits are expected from NA62. For instance, the NA62 dark photon search via $K^+\to \pi^+\pi^0 (\pi^0\to A'\gamma, A’\to e^+e^-)$ is expected to substantially improve the limit from NA48/2~\cite{bib:na48/2pi0Ag} reported in Figure~\ref{fig:DP} left.

Regarding the searches for Heavy Neutral Leptons (HNLs), the latest NA62 results, based on the NA62 Run 1 dataset~\cite{bib:na62keN,bib:na62kmuN} are currently background-limited. Therefore, as the sensitivity scales as $1/\sqrt{N}$, the increase of a factor 4 in the statistics by using the full NA62 dataset would correspond to an improvement of about a factor of 2 in the UL on the $K^+\to \ell^+ N$ branching ratios and on the matrix elements $|U_{\ell4}|^2$.

\section{Conclusions}
The NA62 experiment at CERN is collecting data from 2016 until the start of LS3.
The NA62 dataset will be the world’s largest multi-purpose sample of $K^+$ decays for the next few decades. The NA62 flavour physics programme will deliver multiple prominent results, as the measurement with a target precision of 15--20\% of the $K^+\rightarrow\pi^+\nu\overline{\nu}$ branching ratio, the precise Lepton Universality tests with $K^+\rightarrow\pi^+\ell^+\ell^-$ decays, an updated $R_K$ measurement, and several stringent limits at the level of $10^{-11}$--$10^{-12}$ for the branching ratios of more than ten LFV/LNV $K^+$ and $\pi^0$ decays.
A broad variety of dark sector scenarios can be constrained by NA62 measurements. With the full dataset, substantial improvements are foreseen from the $K^+\to\pi^+X$ (with $X\to$ invisible, $X\to\ell^+\ell^-$, $X\to \gamma\gamma$), the dedicated beam-dump data sample, and the $K^+\to\ell^+N$ searches.

\end{document}